\documentclass{article}

\usepackage[english]{babel}

\usepackage[letterpaper,top=2cm,bottom=2cm,left=3cm,right=3cm,marginparwidth=1.75cm]{geometry}

\usepackage{amsmath}
\usepackage{amssymb}
\usepackage{graphicx}
\usepackage{float}
\usepackage[colorlinks=true, allcolors=blue]{hyperref}
\usepackage{authblk}

\usepackage{xcolor}
\usepackage{xurl}
\usepackage{booktabs}
\usepackage{array}

\title{True Random Numbers as a Free By-Product of Routine DNA Sequencing}
\author[1]{Puru Sharma} 
\author[1]{Gary Yipeng Goh}
\author[1]{Bin Gao}
\author[2]{Milica Djuric-Jovicic}
\author[2,*]{Djordje Jevdjic}

\affil[1]{School of Computing, National University of Singapore, Singapore}
\affil[2]{Innovation Center of the School of Electrical Engineering in Belgrade, University of Belgrade, Serbia}
\affil[*]{correspondence to djordje.jevdjic@ic.etf.bg.ac.rs}

\date{}

\begin{document}
\maketitle
 
\section*{Abstract}


True random numbers underpin digital privacy, but they must be drawn from an unpredictable physical process whose random aspects can be privately observed. We show that DNA sequencing protocols already produce vast quantities of observable randomness as a free by-product of routine experiments. The uncertainty lies not within the molecules themselves, but in where and when each of $N$ well-mixed molecules is observed: its spatial position on a flow cell, the well it occupies, or the moment it threads a nanopore. Reading this observation order as a random permutation of a run's $N$ sequences relative to their lexicographic order, worth up to $\log_2(N!)$ bits, we construct generators for major platforms and library types. Their outputs pass the standard randomness tests on every sequencing technology we tested, and for short-read sequencing the yield can exceed the information content of the genome reconstructed from the same run. Because statistical tests cannot establish unpredictability, we develop a physical model of the source in the context of whole-genome sequencing and identify molecular mass and instrument-induced duplication as key mechanisms of bias and dependence. Using a simple pairwise construction that generates $\approx$0.5 bits per read, we statistically bound the source min-entropy against an adversary who knows DNA sequences, enabling safe \emph{simultaneous} use of sequencing for both reading of DNA molecules and private randomness extraction.


\section{Introduction}


Modern digital privacy, secure communication, and privacy-preserving computation methods fundamentally rest on the unpredictability of random numbers, which they consume in substantial and growing volumes~\cite{dwork2014algorithmic}. The quality of random numbers in this context is determined by their unpredictability rather than their statistical properties only. This disqualifies all previously consumed random sequences, as well as pseudo-random numbers, deterministically expanded from a short seed into a long sequence that appears uniform, but is fully reproducible once the seed is known. High-quality random numbers, also called \emph{true} random numbers, must draw their uncertainty from a nondeterministic physical process whose random features can be observed, digitized, and converted into uniform bits, while accounting for sources of bias and dependence between bits through debiasing~\cite{von195113,dichtl2007bad} or randomness extraction~\cite{tomamichel2011leftover}. Existing physical random number generators commonly rely on dedicated electronic, thermal, nanoscale, or quantum devices and measurement hardware whose primary purpose is generation and observation of randomness~\cite{brown2020random, gaviria2017solution, kulikov2026experimental, herrero2017quantum}. This work instead uses routine high-throughput DNA sequencing protocols to extract randomness while allowing the sequencing experiment to fulfill its primary purpose. 

At molecular scales, uncertainty is abundant: molecules diffuse, collide, mix, and occupy microscopic states whose detailed evolution is intrinsically difficult to predict~\cite{einstein1905motion, frey2005brownian}. Despite this abundance of microscopic uncertainty, harvesting molecular randomness is challenging because individual molecular events are hard to observe directly; most chemical processes are measured only through aggregate quantities. Consequently, only the fraction of molecular randomness that can be observed, digitized, and characterized can serve as a practical source of randomness~\cite{lee2020crystallization}. DNA is exceptionally well suited for observation: unlike two molecules of water, which are indistinguishable from each other, two DNA fragments can be distinguished by their content, i.e., their nucleotide sequences. Because DNA is an essential biological molecule that stores and transmits genetic information, decades of intensive scientific research have led to mature instruments that accurately observe the content of DNA molecules at massive scales, as well as to synthesis methods that create artificial DNA molecules containing designed sequences~\cite{kosuri2014large,ceze2019molecular}. Prior work leveraged this ability to create and observe DNA by synthesizing DNA molecules whose nucleotide sequences are random, sequencing them, and converting the recovered sequences into random bits~\cite{meiser2020dna}. This demonstrated that random DNA \emph{synthesis} can provide large volumes of \emph{observable} randomness. However, harvesting it requires synthesizing random molecules specifically for this purpose and then allocating sequencing capacity to observe them. 

\begin{figure}[!htbp]
    \centering
    \includegraphics[width=\columnwidth]{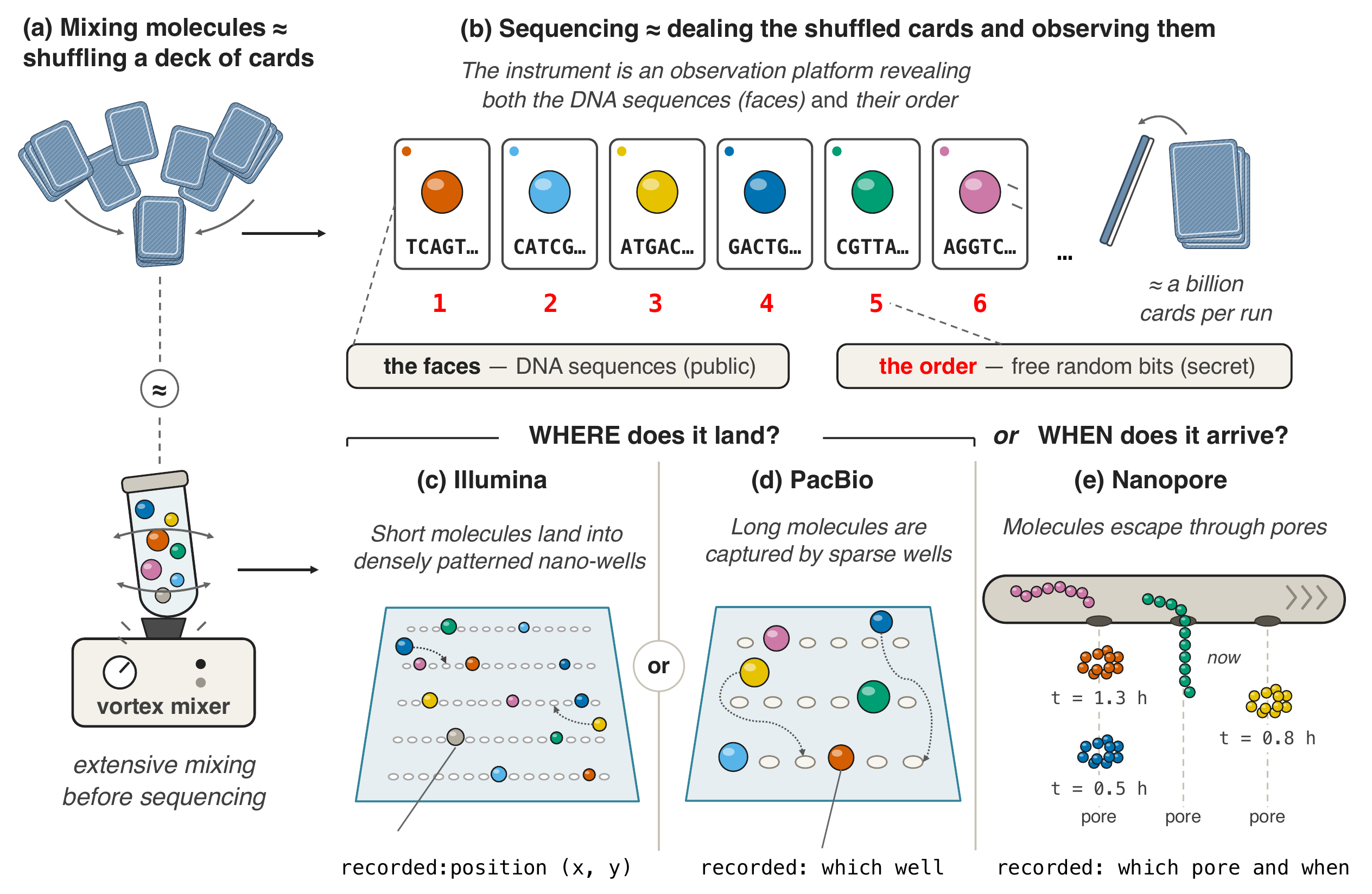}
    \caption{\textbf{Creation and observation of molecular randomness: mixing shuffles the molecules randomly; sequencing observes the shuffle.} \textbf{(a)}~Sequencing protocols involve extensive mixing of billions of DNA molecules in dedicated instruments to achieve homogeneity, shuffling them physically like a deck of cards, after which they are loaded onto a sequencer. \textbf{(b)}~The sequencer then observes both the content and spatial position of molecules. The DNA sequences (card faces) are the intended product of the experiment, and may be public; the order in which they appear is a free by-product, secret and unpredictable even if the sequences are known. \textbf{(c--e)}~Three physical sequencing realizations. On Illumina \textbf{(c)}, short molecules flow across a long and narrow surface (\emph{lane}) containing a dense pattern of nano-wells; a molecule that lands into a nano-well attaches to a primer inside the well, while the instrument records its position. Once seeded, the molecules are replicated (\emph{amplified}) within their nano-wells to generate clusters that can be detected by fluorescence imaging. The illustrated surface corresponds to one tile, a rectangular optical unit within a long lane. On PacBio \textbf{(d)}, the wells are sparser, and the molecules are longer and they diffuse slowly across a rectangular surface before finding a well; the instrument records which well captured it. Multiple molecules landing in one well results in a non-productive well. On nanopore systems \textbf{(e)}, molecules diffuse for hours through a channel until they escape it one by one through thousands of pores; the instrument records which pore and when. Illumina and PacBio realize the shuffle in space (where a molecule lands); nanopore realizes it in time (when it arrives).}
    \label{fig:origin}
\end{figure}

In this work we identify a randomness source that is already present in routine sequencing experiments. Modern DNA sequencing physically processes billions of molecules through mixing, loading, partitioning, immobilization, and capture, while recording where or when individual molecules are observed~\cite{bentley2008accurate,modi2021illumina,rhoads2015pacbio,eid2009realtime,wang2021nanopore}. These stochastic physical events occur regardless of whether the underlying experiment is genomic sequencing, medical diagnostics, synthetic biology, environmental sequencing, or DNA data storage. The randomness we harvest resides not in the nucleotide sequences  but in the unpredictability of the position of individual molecules in space or time after stochastic mixing and diffusion. The extensive mixing of molecules that occurs as part of standard sequencing protocols provides a rich source of molecular randomness. Sequencing instruments, in turn, offer sophisticated platforms for observing and digitizing that randomness at single-molecule resolution: they record the outcomes of stochastic events, such as which molecule is observed at a particular position on an Illumina flow cell, which molecule is loaded into a PacBio zero-mode waveguide, or when a molecule passes through a nanopore (Fig.~\ref{fig:origin}). 

We represent this observed order as a random permutation of the $N$ sequences produced by a sequencing run relative to a fixed canonical ordering, which we take to be their lexicographic (dictionary) order. An unconstrained permutation has $N!$ possible arrangements and can therefore contain up to $\log_2(N!)$ random bits. The permutation can be efficiently represented using its Lehmer code~\cite{lehmer1960teaching} and converted into a random bit stream without assigning randomness to the content. Given that the precise observables vary across sequencing platforms and experimental settings, we develop a family of generators tailored to sequencing technology, library structure, and real-time requirements. In each case, the generator uses information already produced by the sequencing experiment, requiring neither dedicated randomness-generation hardware nor DNA synthesized specifically for this purpose.

Across a wide variety of sequencing experiments, the resulting generators produce random bits at yields close to their respective theoretical limits. For short-read sequencing, these yields can exceed the amount of reconstructed sequence information obtained from the same sequencing run, with all outputs passing the standard randomness tests. Assuming that the underlying permutation is perfectly uniform, which means that all $N!$ outcomes are equally likely, the generated bits are provably unpredictable under our threat model. However, physical processes are rarely perfectly uniform, and passing statistical randomness tests that look for patterns in the output ~\cite{rukhin2001statistical,bassham2010sp,brown2013dieharder} does not prove the uniformity of the underlying process and does not establish how much genuine unpredictability the source provides~\cite{kulikov2026experimental}. In fact, we demonstrate that in the context of whole-genome sequencing (WGS) each sequencing platform suffers from mass-related biases that survive black-box randomness tests and min-entropy estimators. 

To understand the unpredictability of the source, we develop a realistic and tractable physical model of the whole-genome sequencing protocol as a min-entropy source. In our model, the min-entropy is maximized by uniform mixing of molecules prior to loading them onto the sequencer, while mass-dependent transport and capture within the sequencing instrument can bias the observed placement of molecules. During sequencing, the sequencer can report the same molecule twice, either by error (Illumina) or by design (Nanopore), which can introduce dependence into the observed read order. 
Using a simple pairwise construction that produces $\approx0.5$ bits per read, we statistically bound the \emph{min-entropy} of the source under the model: the amount of uncertainty that remains from the perspective of an adversary given the information available to them; our threat model assumes that the adversary knows the DNA sequences and other relevant experimental information, but they cannot observe or influence the microscopic molecular placement while it is forming. Once a min-entropy bound is established, formal techniques such as seeded randomness extraction can produce random bits that remain provably unpredictable under the model, even to an adversary who knows the outcome of sequencing and has infinite computational abilities. This enables the same experiment to support secure randomness generation alongside its primary sequencing purpose, without additional resources, apart from the computation required for extraction. 

Our work establishes high-throughput sequencing as a broadly available source of observable molecular randomness and provides a framework for quantification and secure extraction of that randomness. The evolving diversity of sequencing platforms naturally supports a broad spectrum of operating regimes of the corresponding random number generators, such as high throughput, low latency, real-time operation, portability, and compatibility with existing sequencing workflows. All our results are established on publicly available sequencing datasets and can be reproduced entirely on a commodity computer without any dedicated hardware or wetlab experiments.
\section{Idealized Models with Designed Molecules}
\label{sec:part1}

The perfect conditions for randomness extraction are those under which the observed order is uniformly random, with each of $N!$ possible outcomes being equally likely. This idealized mathematical model sets the upper limit to what we can extract by observing the sequencing order. The key idealization in the model is the assumption that all molecules are of identical mass, and consequently of the same length, given that the mass of a DNA fragment is closely proportional to its length~\cite{dolezel2003nuclear, sambrook2001molecular}. We first assume that all $N$ molecules are distinct.

\subsection{Random bits from Singleton Molecules}
\label{sec:singleton}
\begin{figure}[htbp]
    \centering
    \includegraphics[width=\columnwidth]{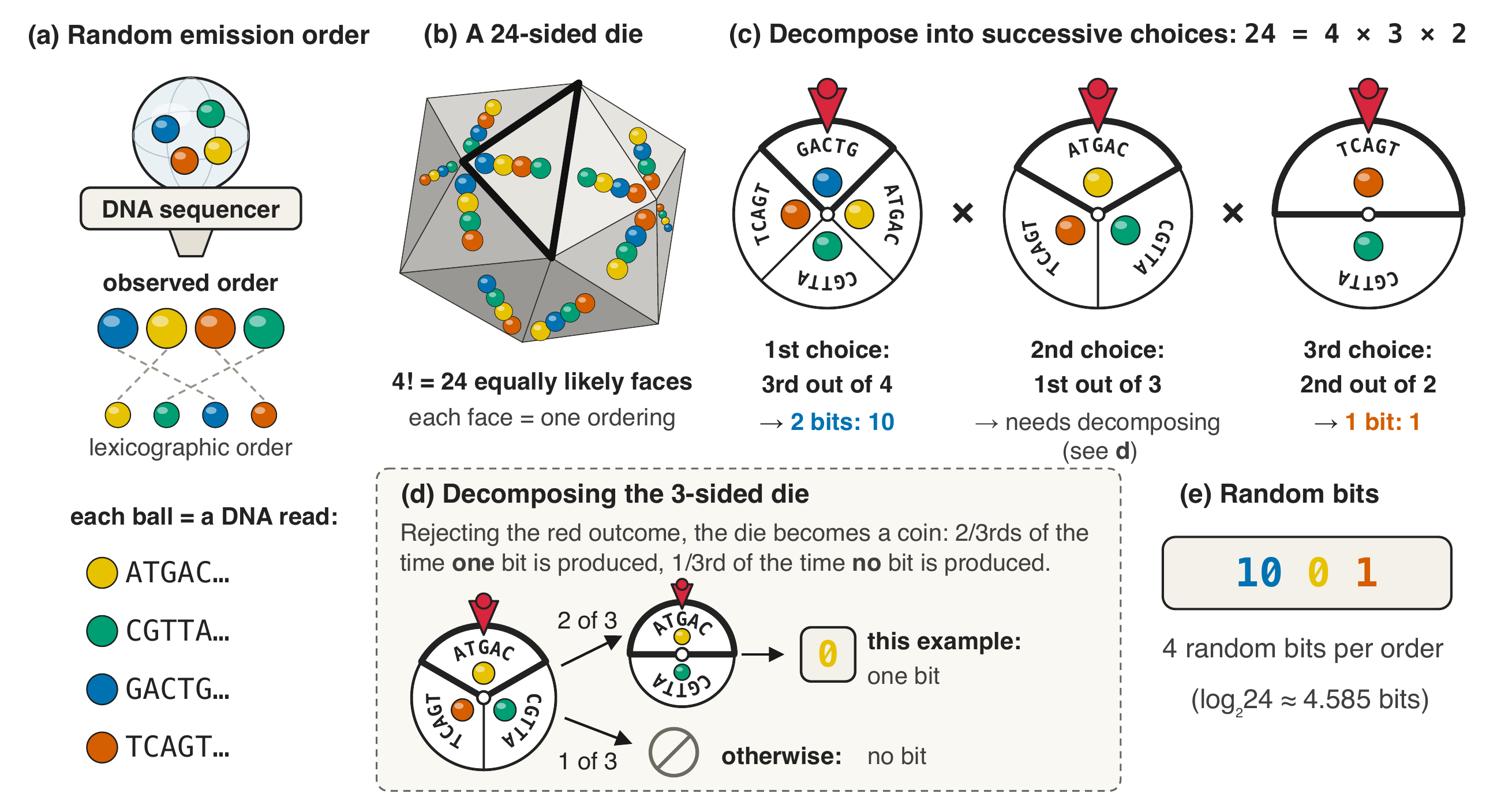}
    \caption{\textbf{Extracting random bits from a uniform permutation of reads.} Worked example for $N=4$ distinct reads, illustrated as colored balls with their sequences. \textbf{(a)}~A sequencer emits the reads in a physically random \emph{observed order}. Sorting the same reads by sequence into lexicographic order (bottom) is a deterministic relabeling that adds no randomness; the dashed lines linking the two orderings define a permutation of $\{1,\ldots,N\}$. If no molecule prefers any readout position, all $N!$ permutations are equally likely. \textbf{(b)}~The permutation is therefore one outcome of a fair $N!$-sided die; for $N=4$, a $24$-sided die ($4!=24$), each face carrying one ordering and the highlighted face marking the observed order. One roll carries $\log_2 24\approx4.585$ bits. \textbf{(c)}~The roll is decomposed into successive choices, $4\times3\times2=24$, drawn as lottery wheels whose pointer marks the choice: the first read has lexicographic rank $3$ among the $4$ reads ($\rightarrow$ $2$ bits, \texttt{10}), and the third read is the $2$nd of the remaining $2$ ($\rightarrow$ $1$ bit, \texttt{1}). Powers of two can emit whole bits directly, but the middle factor of $3$ requires rejection sampling.\textbf{(d)} the second choice ($1$ of $3$) is not a power of two, but rejecting one outcome (here the red read) turns it into a coin (a $2$-choice wheel) that emits one bit for two of the three outcomes and rejects the third; in this example one bit is produced. \textbf{(e)}~Concatenating the choices gives the extracted uniform random bits (\texttt{10\,0\,1}; four bits for this order). The full generator realizes this construction at scale: the Lehmer code is the mixed-radix form of these successive independent choices, which the extractor accumulates into chunks and converts to bits by power-of-two rejection sampling, recovering $\approx99.97\%$ of the available $\log_2 N!$ bits (Methods).}
    \label{fig:overview}
\end{figure}

To turn the sequencing order into bits, we first perform a deterministic relabeling by sorting a run's $N$ \emph{distinct} reads into lexicographic order, giving each read a unique integer rank; the sorting is a deterministic function of the content and it adds no randomness: it simply enumerates the reads, leveraging our ability to identify DNA fragments individually by their content. The order in which the instrument reports the reads is then a permutation without repetition of $\{1,\ldots,N\}$, and if every permutation is equally likely, the order represents a single roll of a giant and fair $N!$-sided die, as illustrated in Figure~\ref{fig:overview}. The random bits are then extracted by deterministically encoding this permutation using the Lehmer code~\cite{lehmer1960teaching}. For each position, the code records the number of elements to its right with ranks smaller than that of the current element. This creates a huge mixed-radix integer that is uniform over all $N!$ possibilities. Computing the whole integer precisely is difficult in practice, but also unnecessary: we accumulate the choices into chunks of up to 4096 bits ($2^{4096}$ in value) before emitting them through power-of-two rejection sampling (Methods) and recover $99.97\%$ of the theoretical $\log_2(N!)$-bit ceiling, without introducing or removing any bias. 

\begin{figure}[htbp]\centering
\includegraphics[width=1\columnwidth]{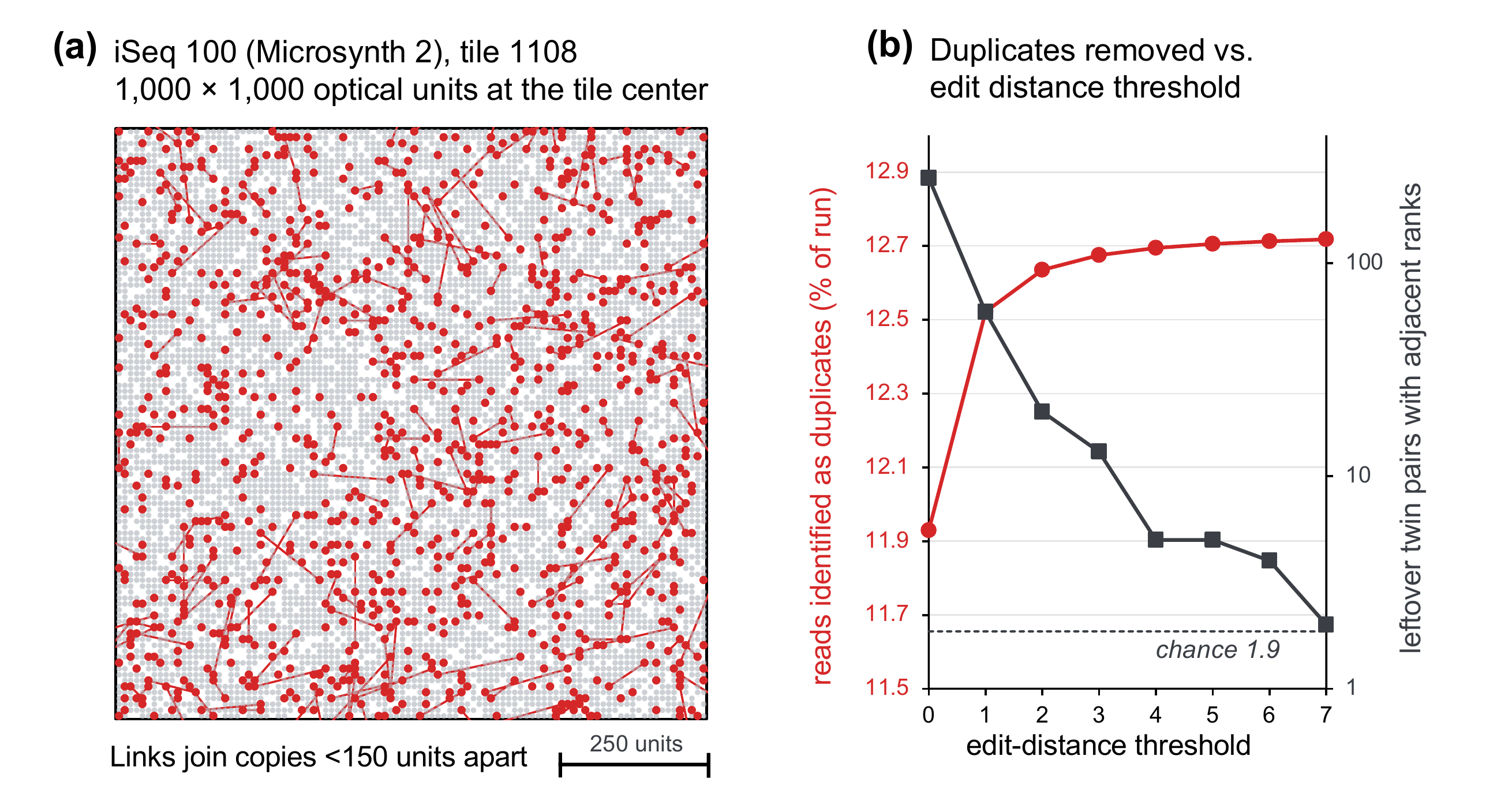}
\caption{\textbf{Sequencer-induced duplicates.}
\textbf{(a)}~Cluster positions within a $1{,}000\times1{,}000$-unit region at the center of tile 1108 of the
``Microsynth2'' random-synthesis library~\cite{meiser2020dna} (iSeq~100). Red clusters contain a 64-nt random
region that recurs elsewhere within the lane within edit distance~7 (14\,\% of the clusters in this region, vs.
12.7\,\% run-wide); lines connect duplicates within 150~units of each other;  the tile is located in the middle of the lane. \textbf{(b)}~The fraction of all reads eliminated as duplicates levels off as the edit-distance threshold is raised from 0 (identical 64-mers) to~7 (red line, left axis). Consecutively emitted reads whose 64-nt UMIs are lexicographically adjacent are a strong indication of duplication obscured by sequencing errors: their number (black line, right axis on a logarithmic scale) drops with edit distance from 252 to~2, against 1.9 expected by chance.} 
\label{fig:duplicates}
\end{figure}

Some experimental setups closely match this idealized model, the best example being synthetic DNA libraries designed to contain random nucleotide sequences. The ``Microsynth2'' preparation of Meiser et al.~\cite{meiser2020dna} contains designed DNA of  fixed length at 105-nucleotide,  balanced GC-content ($\approx50\%$), and identical structure: 64 random bases in the middle that are a product of controlled random synthesis, and the same prefix and suffix to facilitate sequencing and enable identification of the random region. After sequencing on Illumina iSeq~100, the output contains 6.09 million single-end reads, over 99.99\% of which are unique when observing the entire 151-nt reads. However, when observing the 64-nt random region, which acts as a unique molecular identifier (UMI), our analysis finds that 12.7\% of reads have at least one identifiable duplicate: a small fraction ($\approx1.9\%$) are genuine PCR duplicates created by the sequencing protocol and evenly distributed across the lane; the larger fraction ($\approx10.8\%$) are sequencing duplicates that appear within a well-defined radius of the original and are fabricated by the instrument. These include Exclusion/Amplification (\emph{ExAmp}) duplicates, created when an already seeded molecule self-replicates into a neighboring nano-well, and \emph{optical} duplicates, which arise due to optical errors during the fluorescence imaging of molecules (Figure~\ref{fig:duplicates}a). In both cases, the instrument reports two reads of the same molecule within immediate proximity of each other. Standard tools such as Picard~\cite{Picard2019toolkit} and Clumpify~\cite{bushnell2014bbmap} allow identification of such duplicates, but the tools must be used carefully: although retaining one copy, typically the one with the highest sequencing quality, and removing the others is sufficient for a genomic analysis, our context requires knowledge of where the original molecule landed, which we cannot determine with certainty. Any heuristics, such as keeping the first encountered copy or even choosing one at random, could still introduce bias. Thus, both copies must be excluded. Our conservative deduplication does not rely on tools, and instead involves exhaustive clustering of the 64-nt UMI regions of all reads by edit distance to identify those without any duplicate within edit distance of 7 (Figure~\ref{fig:duplicates}b), which we call \emph{singletons}.

Our order-based extraction based on the 87.3\% confirmed singletons yields 110,998,422 random bits with a mean bit value of 0.499961, which is sufficient to run the full NIST SP~800-22 suite in its canonical 100$\times$ 1 Mbit form~\cite{bassham2010sp}: the output passes all tests, 0 of 188 tests flagged (Table~\ref{tab:illumina-nist-eval}). Notably, the yield is $\approx10.3\times$ higher compared to the random content extracted from the same library in the context of the primary experiment~\cite{meiser2020dna}, while meeting the same bar: passing the output tests. The yield advantage of the order-based extractor stems from its independence from biases and other imperfections present in the content; the content-based extractor loses most of its yield in trying to accurately identify the content and remove the synthesis biases present in it. Another advantage in this case also comes from the short length of the molecules: the shorter the molecules, the less information is contained in each, and the more of them need to be sequenced; the increased number of molecules increases the aggregate uncertainty about their spatial placement within the sequencer. In this case, each read contributes approximately $\log_2(N/e)\approx20.9$ random bits, corresponding to $\approx0.14$ bits per sequenced base when considering the full 151-nt read, the highest yield per sequenced nucleotide in our experiments, or 0.33 bits per base when considering only the random 64-nt region. Importantly, the two sources of randomness in this experiment, sequence content and read order, are orthogonal to each other.

\begin{table}[htbp]
\centering
\resizebox{0.8\columnwidth}{!}{%
\begin{tabular}{|l |c | c | c|}
 \hline
\textbf{Test Name} & \textbf{p-value} & \textbf{Proportion} & \textbf{Result} \\
  \hline
Frequency & 0.739918 & 100/100 & Pass \\
Block Frequency & 0.009535 & 99/100 & Pass \\
Runs & 0.719747 & 99/100 & Pass \\
Longest Run & 0.999438 & 98/100 & Pass \\
Binary Matrix Rank & 0.275709 & 99/100 & Pass \\
Discrete Fourier Transform & 0.289667 & 99/100 & Pass \\
Non-overlapping Template Matching & 0.026948 & 96/100 & Pass \\
Overlapping Template Matching & 0.534146 & 97/100 & Pass \\
Universal & 0.514124 & 99/100 & Pass \\
Linear Complexity & 0.971699 & 100/100 & Pass \\
Serial & 0.085587 & 98/100 & Pass \\
Approximate Entropy & 0.401199 & 99/100 & Pass \\
Cumulative Sums & 0.474986 & 100/100 & Pass \\
Random Excursions & 0.042808 & 54/55 & Pass \\
Random Excursions Variant & 0.016717 & 54/55 & Pass \\
 \hline
\end{tabular}%
}

\caption{NIST~SP~800-22 statistical-test results for the ``Microsynth2'' random-synthesis library sequenced on iSeq~100~\cite{meiser2020dna}: the $\approx$111~Mbit extracted from the 5.31~million singleton reads (of 6.09~million) whose 64 random bases lie at edit distance eight or more from every other read in the run, evaluated at the canonical $100\times1$~Mbit configuration. For test families consisting of multiple sub-tests (e.g., the 148 non-overlapping templates), the sub-test with the worst-case (lowest) proportion of passing streams and its uniformity $p$-value are reported. The minimum pass rate is $96/100$ ($54/55$ for the random-excursion tests, of which 55 streams qualified); all fifteen test families pass. Detailed results of output testing for all other datasets can be found in Supplementary Note 4.}

\label{tab:illumina-nist-eval}
\end{table}

\subsection{Random bits from Duplicate Molecules}
\label{sec:storage}
\begin{figure}[htbp]
    \centering
    \includegraphics[width=1\columnwidth]{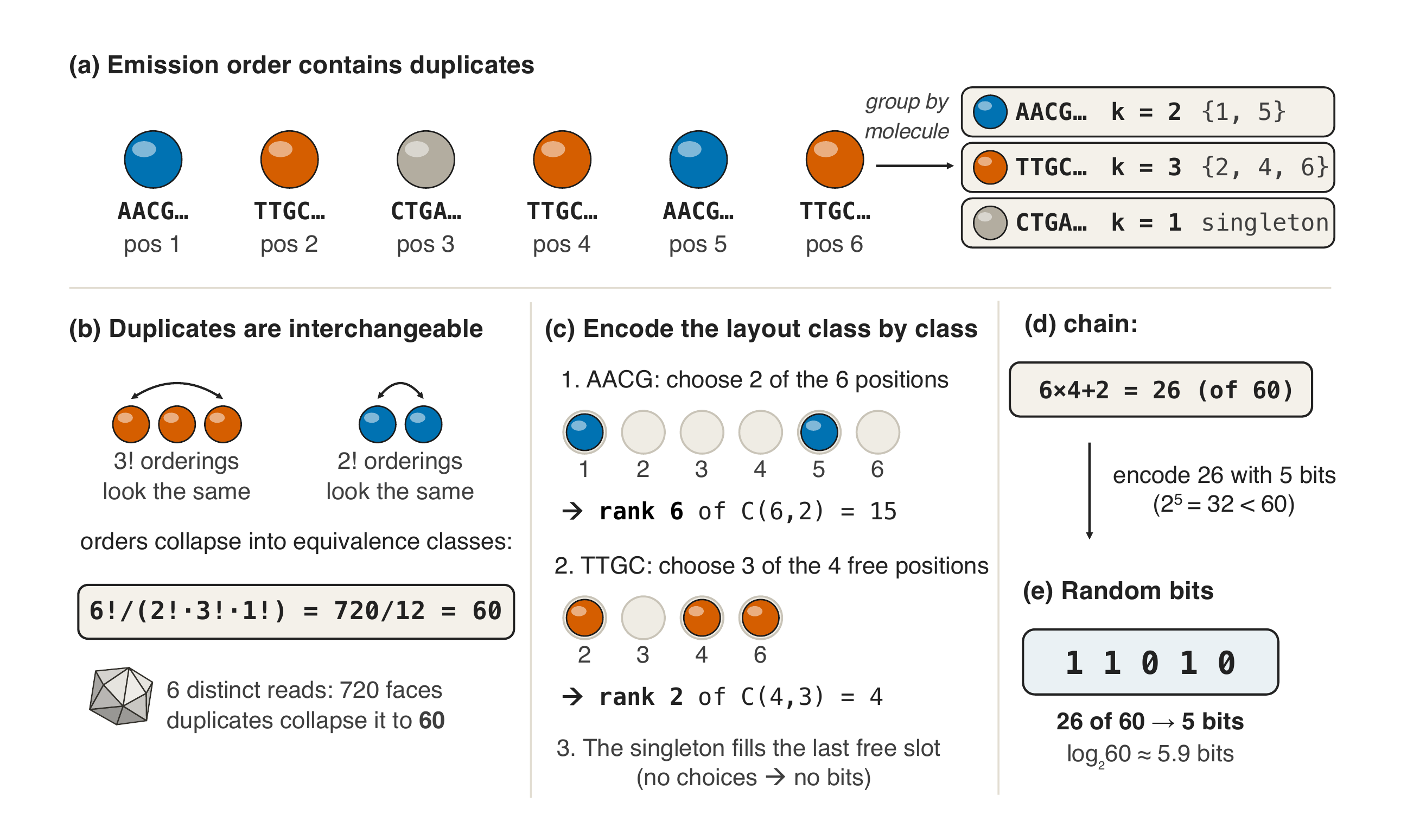}
    \caption{\textbf{The multi-set generator} extracts randomness in DNA data storage libraries. The illustrated example has $N=6$ reads from three molecules: blue appears twice, red appears three times, and grey appears once. \textbf{(a)}~The emitted read order contains repeated molecules. Grouping reads by molecule identity gives each molecule's copy count $k$ and the positions its copies occupy. \textbf{(b)}~Duplicates are interchangeable: swapping them does not change the observable order. Thus the $N!$ labeled orderings collapse into equivalence classes of size $\prod_j k_j!$, leaving $N!/\prod_j k_j! = 6!/(2!\,3!\,1!) = 60$ distinguishable orders out of $720$ orders that six distinct reads could produce. \textbf{(c)}~A distinguishable order is specified by the positions occupied by each molecule. For each class, we rank its occupied positions among the remaining available positions, using colexicographic order. Blue molecules occupy $2$ of the $6$ positions, giving rank $6$ among $\binom{6}{2}=15$ choices. The red ones then occupy $3$ of the $4$ remaining positions, giving rank $2$ among $\binom{4}{3}=4$ choices. The grey singleton fills the only free position left and contributes no additional choice. Chaining these ranks gives one integer: $6\times4+2 = 26$ out of $60$. \textbf{(d)}~Power-of-two rejection sampling on $[0,60)$ converts this integer into uniform bits (Methods) by finding the largest power-of-two under 60, which is $32=2^5$ and encoding $26$ as a 5-bit number; \textbf{(e)} in this example it emits \texttt{11010}, i.e., five bits out of possible $\log_2 60\approx5.9$ random bits.}
    \label{fig:process}
\end{figure}

An important class of designed DNA molecules (oligos) drives emerging data-storage systems, where information is stored in many short DNA molecules of identical length and structure~\cite{church2012next, goldman2013towards, bornholt2016dna,erlich2017dna,organick2018random}. 
The key difference is that synthesis is not random: the molecules are fully known in advance, and every molecule is synthesized in millions of copies intentionally to provide physical redundancy. Sequencing protocols in this context typically include extensive PCR amplification prior to sequencing~\cite{bornholt2016dna, erlich2017dna, organick2018random}, causing exponential replication of molecules, so reads are expected to have many duplicates by design. The observed order therefore forms a multi-set permutation, and assuming that all orders are equally likely, our multi-set extractor (Methods) produces truly random bits by simply encoding the observed multi-set permutation using basic combinatorics. As illustrated in Figure~\ref{fig:process}, for every class of $k$ identical molecules, we count the possible ways to place them into $p$ available positions and encode the observed placement. The difference in this case is that we do not extract randomness from the mutual position of identical molecules. 

We look at three experimental realizations of routine file retrieval in DNA storage that are well captured by our multi-set model: $\approx$9.1MiB encoded in 607,150 150-nt oligos and sequenced on Illumina NextSeq~\cite{organick2018random}, $\approx$2MiB of various files encoded in 72,000 designed 199-nt oligos and sequenced on MiSeq~\cite{erlich2017dna}, and 210KiB encoded into 11,910 150-nt oligos and sequenced on NovaSeq 6000~\cite{lin2022managing, sharma2023efficiently}. Because all molecules are expected to have a duplicate, our deduplication removes only the sequencer-induced duplicates, along with the affected originals, while retaining the genuine duplicates (Methods). Among the remaining reads, the unique reads greatly outnumber the reference molecules in all three experiments, which is expected: copies can be distorted by errors during synthesis, PCR amplification, or library preparation, increasing the number of genuinely unique molecules; but they could also simply be observation (sequencing) errors of otherwise identical molecules. Treating all similar copies as different molecules and extracting entropy from their mutual position could result in drawing entropy from alternative sources, such as sequencing errors, rather than molecule placement. We sidestep this problem by mapping each read to its designed reference molecule using standard methods~\cite{li2018minimap2} and discarding reads that cannot be confidently    mapped. All reads mapping to the same reference are then treated as identical elements of the multi-set permutation, trading some yield for uniformity. When ranking molecules lexicographically, we compare their designed reference sequences rather than the raw reads, thereby eliminating the impact of sequencing errors on the output. The designed reference sequence is also used as the molecule's identity in deduplication: when two noisy reads of the same reference molecule land within the maximum distance defined by the flow-cell type, they are treated as identical and both are filtered out as sequencer-induced duplicates (Methods).  

Using the multi-set generator in these three setups, we produce 284, 236.7, and 95.8 Mbit respectively (Table~\ref{tab:summary}), all passing the standard NIST tests; the yield is 3.7x, 13.8x, and 56x higher compared to the amount of encoded digital data, which is more than enough to one-time-pad that same data (Discussion). The high yield relative to encoded data is supported by redundancy of all origins: designed physical copies, PCR duplicates, high sequencing coverage, storage error-correction and coding. Although normally considered overhead in the context of DNA sequencing and data storage, these redundancies greatly contribute to the total yield of random bits. Interestingly, the yield per read of about $\approx\log_2(M)$ bits, where $M$ is the number of designed reference molecules, matches the capacity loss of index-based coding that DNA storage systems employ to establish order between shuffled reads~\cite{shomorony2021dna}: the coding loss is recovered in the form of random bits.

\subsection{The Half-Bit Construction: Real-Time Generator and Diagnostic}
\label{sec:halfbit}
If a permutation is uniformly random, any subset of its elements must also have a uniform relative ordering, and the relative orderings of disjoint subsets must be mutually independent. We can test these properties at a much smaller scale by processing the sequencing file two consecutive reads at a time. For each pair, we output 1 if the first read is lexicographically greater than the second, and 0 otherwise. Identical pairs are skipped as ties and counted separately for dependence diagnostics. We refer to this construction as the \emph{half-bit}. Because it does no packing or mixed-radix encoding across a large permutation, the half-bit maps any local correlation between neighboring reads directly onto its output. When applied to raw sequencing output, this mechanism becomes a sensitive and light-weight diagnostic that can reliably detect sequencer-induced duplicates with just a few thousand reads without any tools or a reference genome. Supplementary Note 5 compares the statistical test failures of different constructions on unfiltered reads and demonstrates the diagnostic power of the half-bit.

When applied to correctly deduplicated reads, the construction acts as a generator with a maximum rate of 0.5 bit per read and tests the uniformity across pairs of neighboring reads. This construction also allows us to model the source as a Santha-Vazirani one~\cite{santha1986generating} and analyze its unpredictability in Section~\ref{sec:part2}. Because it requires only two reads at a time, this generator could produce randomness in real-time for nanopore-based sequencers that do not require deduplication. At the same time, it only tests if neighboring reads are mutually exchangeable, without requiring all $N!$ orderings to be equally likely, and is therefore robust to global patterns across non-adjacent reads. 

\begin{table}[htbp]
\centering\small
\resizebox{\columnwidth}{!}{%
\begin{tabular}{|l|l|l|r|r|r|r|}
\hline
\textbf{Dataset} & \textbf{Platform} & \textbf{Construction} & \textbf{Units} & \textbf{Yield} & \textbf{Content} & \textbf{Ratio} \\
\hline
random 64-mers (Microsynth 2) & iSeq 100 & singleton Lehmer  & 5.31\,M singletons of 6.09\,M & 111.0\,Mbit & 10.8\,Mbit & 10.28 \\
random 64-mers  (Microsynth 1) & iSeq 100 & singleton Lehmer  & 2.41\,M singletons of 2.74\,M & 47.5\,Mbit & 9.87\,Mbit & 4.82 \\
random 64-mers (Eurofins) & iSeq 100 & singleton Lehmer  & 2.61\,M singletons of 2.98\,M & 52.0\,Mbit & 11.4\,Mbit & 4.54 \\
DNA storage, low coverage & NextSeq 500 & mapped multi-set & 607{,}150 strands & 284.0\,Mbit & 76.3\,Mbit & 3.72 \\
DNA storage, medium coverage  & MiSeq & mapped multi-set & 72{,}000 strands & 236.7\,Mbit & 17.2\,Mbit & 13.78 \\
DNA storage, high coverage  & NovaSeq 6000 & mapped multi-set & 11{,}910 strands & 95.8\,Mbit & 1.72\,Mbit & 55.67 \\
HG002 WGS (42$\times$), Illumina  & NovaSeq X & singleton Lehmer & 333.3\,M of 431.0\,M pairs & 7.95\,Gbit & 6.18\,Gbit & 1.29 \\
HG002 WGS (58$\times$), Illumina & NovaSeq 6000 & singleton Lehmer & 316.1\,M of 597.3\,M pairs & 8.47\,Gbit & 6.18\,Gbit & 1.37 \\
HG002 WGS (34$\times$), Illumina & NovaSeq 6000 & singleton Lehmer & 222.3\,M of 348.4\,M pairs & 5.84\,Gbit & 6.18\,Gbit & 0.95 \\
HG002 WGS (37$\times$), PacBio & Revio HiFi & singleton Lehmer & 8.35\,M reads & 176.8\,Mbit & 6.18\,Gbit & 0.0286 \\
HG002 WGS (10$\times$), ONT  & PromethION & per-pore Lehmer & 2.38\,M reads, 2{,}456 pores & 20.7\,Mbit & 6.18\,Gbit & 0.0033 \\
HG002 WGS (10$\times$), ONT & PromethION & per-pore half-bit & 2.38\,M reads, 2{,}456 pores & 1.2\,Mbit & 6.18\,Gbit & 0.0002 \\
\hline
\end{tabular}%
}
\caption{Random-bit yield compared with the information content reconstructed from the same sequencing run. The content bits are the reconstructed content from the sequencing run in the context of the primary experiment: for the three random-synthesis libraries it is the random bits extracted from their content by the published methodology~\cite{meiser2020dna}; for the DNA data storage libraries, the content is the encoded payload; for whole-genome sequencing, the content is the reconstructed genome. For the standard reference genome HG002 we use the haploid GRCh38 primary assembly with 3{,}088{,}286{,}401 base pairs, and assume 2 bits per base; the number in parentheses indicates the sequencing coverage: total sequenced bases, before any deduplication, divided by the genome length.}

\label{tab:summary}
\end{table}

\begin{figure}[htbp]\centering

\includegraphics[width=\columnwidth, trim=1.9cm 1.7cm 2.2cm 1.5cm, clip]{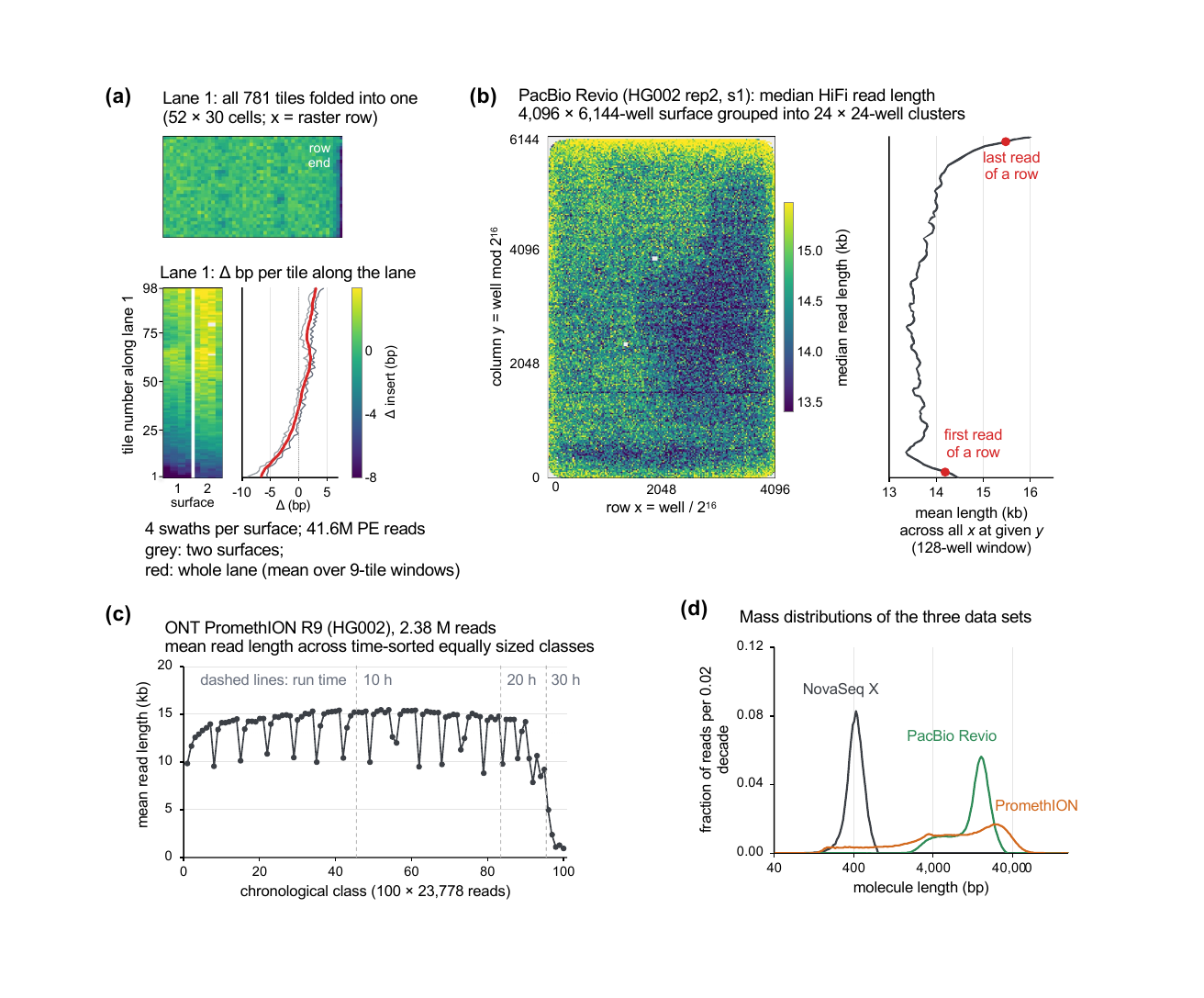}
\caption{\textbf{Platform-specific spatial and temporal mass structures.} \textbf{(a)} Top: ~length heatmap of a tile frame ($52\times30$ cells), averaged across the entire lane~1 of the NovaSeq~X HG002 run (41.6~million retained pairs, 781 tiles); the map is flat except at the end of every raster row, where inserts are 7~bp shorter; Bottom: two lane surfaces with four vertical swaths, each cell representing a tile across 98 tile positions,
with a mass profile along the lane (grey: surfaces; red: whole lane, 9-tile mean): inserts lengthen by 8.5~bp from tiles~1--10 to tiles~89--98. The heatmap color indicates the deviation from the lane-wide mean insert length of 431 bp. \textbf{(b)}~Median HiFi read length over a PacBio Revio cell (HG002, 8.35~million reads) in $24\times24$-well clusters drawn to scale on the $4{,}096\times6{,}144$-well ZMW array ($x$, row; $y$, position along the row; clusters with fewer than 40 reads blank); color spans the 5th--95th percentiles, 13.4--15.5~kb. Right: mean length along $y$ (all rows, 128-well window), 14.2~kb at the bottom edge and 15.5~kb at the top. The read-out order scans each row along $y$, so a row wrap places these two edges next to each other in the read order. \textbf{(c)}~The PromethION HG002 run (2.38~million reads, 64~h) sorted by start time and cut into 100 classes of 23,778 reads; mean read length per class. The mean rises from 9.8 to 15~kb and falls to $\approx1$kb towards the end; the periodic dips are a consequence of the 90-minute pore scans that reconfigure each channel. \textbf{(d)}~The three length distributions as fractions of reads per 0.02 decade: Illumina insert (median 423~bp), PacBio HiFi read (14.5~kb) and nanopore read (8.1~kb). Note the logarithmic scale.}
\label{fig:spatial-temporal}
\end{figure}

\section{Randomness from Routine Whole-Genome Sequencing}
\label{sec:routine}
In contrast to designed molecules, WGS molecules are created by random fragmentation of long chromosomes, and have a wide distribution of mass, as shown in Figure~\ref{fig:spatial-temporal}d, which may affect their placement within the sequencer. Figure~\ref{fig:spatial-temporal} demonstrates mass-driven spatial and temporal biases when sequencing a standard and widely characterized human genome (HG002) from the Genome in a Bottle (GIAB) project, on three different platforms. Because shorter molecules generally diffuse faster, differences in fragment length can affect their spatial distribution during capture. On the Illumina NovaSeq X, the median fragment length of molecules gradually increases along the lane, with the mean length in the last tile being $\approx2.6\%$ longer than in the first, and all tiles see a sharp mass drop (7bp) at the row end (Figure~\ref{fig:spatial-temporal}a). The mass effect is more clearly visible on PacBio Revio (Figure~\ref{fig:spatial-temporal}b), where the median fragment lengths measured in 24 $\times$ 24-well regions vary substantially across the surface, spanning approximately 15\% between the 5th and 95th percentiles. On Nanopore sequencers, molecules diffuse throughout the entire sequencing, so the impact of mass is even more pronounced (Figure~\ref{fig:spatial-temporal}c). 

\subsection{Molecular Identity in WGS}
\label{sec:molecular_wgs}
While designed molecules have well-defined identity, in WGS the identity of a molecule is more challenging to define, and we may not be able to decide with certainty if two molecules are a copy of each other or substantially overlapping molecules created by independent fragmentation of the genome: at standard $\approx35x$ coverage, every base of a genome is covered by $\approx35$ different molecules, thus the molecules overlap significantly by design. The problem can be fully side-stepped using unique molecular identifiers (UMIs): short sequences created by random synthesis and appended to molecules prior to sequencing; UMIs can identify copies of any origin, as demonstrated in Section~\ref{sec:singleton}. However, UMIs involve additional synthesis and sequencing costs and additional wetlab work, and accurate deduplication is not important enough in genomics to justify its universal use in routine WGS.

For UMI-free libraries we establish their \emph{genomic} identity by mapping the reads to the coordinates  of the reference genome, similar to Picard. We use this genomic identity for lexicographic ranking and content-based deduplication of reads: we keep only those reads that have no duplicate of any origin mapped to the same \emph{genomic} coordinates regardless of their spatial locations during sequencing (Methods). This approach makes no assumptions about either sequencing errors or exact distance between duplicates, and is fully replicable by an adversary who knows the sequences, as it does not require knowledge of the spatial distance between molecules.

\subsection{Singleton Construction in WGS}
\label{sec:singleton_wgs}
Using the genomic identity of reads, we apply the singleton construction from Section~\ref{sec:singleton}, which results in bits that pass all standard output tests, including DieHarder~\cite{brown2013dieharder} tests which we run on yields above 1GB (Supplementary Note 4). As shown in Table~\ref{tab:summary}, an Illumina WGS run at approximately $35\times$ coverage can yield a number of random bits comparable to the size of the haploid reference genome encoded at two bits per nucleotide. This is not true for long-read technologies (PacBio and ONT), because their reads are orders of magnitude longer and there are far fewer of them. The reason why tests are insensitive to mass-based biases is that mass is largely orthogonal to lexicographical order. DNA fragmentation methods are not purely random and have systematic preferences for certain sites~\cite{poptsova2014nonrandom}, and as a result, we observe a small correlation between fragment length and lexicographic rank. Kendall's rank correlation coefficient $|\tau|$ is $\approx2\cdot10^{-3}$ for Illumina, $0.015$ for PacBio, and $0.042$ for Nanopore experiments in Figure~\ref{fig:spatial-temporal}, which is insufficient for the tests to see. The resulting bits are therefore statistically indistinguishable from random, but to what extent they are unpredictable depends on the knowledge of the assumed adversary: most importantly, whether or not the adversary knows the DNA sequences. 

Assume a hypothetical small sequencer that emits only two DNA reads per run. The sequencer is mass-biased, emitting the longer molecule first with probability $\frac{1}{2}+\beta$, for $ 0 \leq \beta \leq \frac{1}{2}$. We emit one random bit based on whether the molecule that arrived first was lexicographically greater. Consider two hypothetical adversaries: $HA_1$, who does not know the two sequences, and $HA_2$, who does. Both adversaries know that the first molecule will likely be the longer one, but the outcome of lex-comparison is unpredictable for $HA_1$ except for any lex-length coupling. However, $HA_2$ knows the sequences and can compare their masses and correctly predict the emission order and the outcome of lex-comparison if the longer molecule is indeed emitted first. Across repeated runs, $HA_1$ gains on average $\log_2(1 + 2\beta\cdot|\tau|) \approx 2.9\beta\cdot|\tau|$ bits per generated bit, whereas $HA_2$ would predict $\frac{1}{2}+\beta$ of them correctly (Methods). At an extreme tilt $\beta=\frac{1}{2}$, $HA_1$ sees a largely unpredictable stream, except for $\approx1.44|\tau|$, which is $3\times10^{-3}$ on Illumina NovaSeq X, while $HA_2$ would be able to predict every bit.

\section{Bounding and Extracting the Unpredictability in Whole-Genome Sequencing}
\label{sec:part2}

We develop a simple and realistic physical model of the source under which we bound its min-entropy conditional on the knowledge of a worst-case adversary. We use the half-bit construction, which is the one that exposes biases and one that allows us to perform a conservative analysis. The construction also enables us to perform extensive black-box measurements of min-entropy in a conservative fashion for an independent confirmation of the model (Suppl. Note 2). 

\subsection{The Hierarchy of Adversaries}
\label{sec:adversary}
The following adversaries are relevant to our analysis, ordered by their knowledge: The \textit{private-content} adversary ($A_0$) may know the exact sample we are sequencing (HG002, the standard human genome for sequencer benchmarking), the exact instrument details (e.g., Illumina NovaSeq X, flow-cell type, lane 1), and the exact protocols and methods used, but does not know the outcome of sequencing. The most consequential adversary is the \textit{public-content} adversary ($A_1$) who is given all resulting DNA sequences stripped of coordinates and sorted deterministically. By mapping the reads to the reference genome $A_1$ can infer the mass of each molecule (mapping required for Illumina). Supporting this adversary is essential to allow sequencing runs to be used for both purposes simultaneously. For the purpose of the analysis, the \textit{co-tenant} adversary ($A_2$) further knows the exact set of coordinates that our reads occupy; assuming $N$ sequenced molecules and $M$ wells, there are $C(M,N)=\binom{M}{N}$ ways to choose N out of M wells to be occupied, which is a huge number at a reasonable loading factor $L=N/M$ (typically 0.3 to 0.8), but $A_2$ knows the correct occupancy; this could be a worst-case sequencing co-tenant holding accurate occupancy information about their own molecules, understanding any mass gradients specific to that run, and who can accurately infer the set of locations our molecules occupy. $A_2$ could thus infer the exact two locations that are compared at every step, but does not know what molecules occupy them. Finally, the \textit{oracle} adversary ($A_3$), similar to $HA_2$, knows even that: for every window of two occupied locations $A_3$ knows the pair of molecules that occupy them, but does not know which molecule is where. There are $\frac{N!}{2^n}$ ways ($n\approx N/2$) to pair up molecules once the set of occupied slots is fixed and $A_3$ knows the exact pairing. We derive a bound for $A_3$, which then trivially holds for $A_1$ and $A_2$, although loosely: the two levels of ignorance that separate $A_1$ and $A_3$ create additional uncertainty for $A_1$ and $A_2$. All adversaries have infinite computing abilities and memory capacity.

\subsection{Physical Model}
\label{sec:physics}
Our physical model assumes that mixing uniformly randomizes the positions of molecules within the liquid (assumption \#1): sufficient mixing will eventually allow any molecule to reside at any location within the liquid regardless of its mass and starting position, which is also essential for productive sequencing. The premise is also easy to engineer in practice, because mixing is cheap. Note that insufficient mixing could leave molecules that were created in physical proximity, such as PCR copies, spatially correlated beyond optical/ExAmp duplicates, which is not what we see on any DNA storage library.

If we could capture the state of all molecules at the end of mixing, we would be able to extract full min-entropy. However, no sequencing is a perfect observation of that state: on all instruments, the variation in mass impacts the movement of molecules within the particular geometries of the instrument. On Illumina and PacBio instruments, diffusion continues until the molecules are immobilized, creating patterns as shown in Figure~\ref{fig:spatial-temporal}, while in the case of nanopores the molecules diffuse throughout the sequencing process. We assume that mass is the only physical property of molecules that drives their physical placement on all platforms (assumption \#2); other features, such as GC-content, are known to affect the probability of a molecule begin successfully amplified and sequenced~\cite{bentley2008accurate}, but we find that  GC content has little to no impact on geometric placement (Supplementary Note X). We further assume that at loading DNA molecules have largely independent thermal trajectories through Brownian motion, and the molecules are well-separated in the liquid (with micrometer separations between 100 nm molecules on Illumina at loading concentration of $0.1$--$1$ nM), so that the molecules are out of collision with each other most of the time~\cite{frey2005brownian, batchelor1976brownian}. Consequently, the probability of placement of molecule with mass $m$ at location $l$ can be represented as a product of per-molecule factors $\pi(l,m)$, such that $\pi(l,m)=g_l(m)\cdot c(l)/p(m)$, where $g_l(m)$ is the probability density of mass at location $l$, $c(l)$ is the well occupancy, and $p(m)$ is the overall mass distribution (assumption \#3). As a result, the orders of different windows are conditionally independent given the common mass field and the molecule pairing as known to $A_3$, which is the essence of the assumption.

On Illumina platforms, the observation of the placement can be affected by optical/ExAmp duplicates. On Nanopore platforms with duplex sequencing, the two complementary strands of a double-stranded DNA molecule are both read through the pore in succession as intended redundancy. In both cases, the placement itself is driven only by mass, but the sequencer introduces dependence during observation, which must be either eliminated or accounted for.


\subsection{Bounding the Mass Channel}
\label{sec:mass}
Given $N$ singleton reads the half-bit construction creates $n=N/2$ pairs of molecules and compares them in $n$ rounds. While the public-content adversary ($A_1$) knows all sequences, the oracle adversary ($A_3$) also knows the exact pair of molecules compared in every round. Let $\sigma=(x_1,x_2,...,x_n)\in\{0,1\}^n$ denote the secret placement within each pair, with $2^n$ possible placements consistent with $A_3$'s pairing knowledge, and $\sigma^w$ denote $\sigma$ with the value of $x_w$ flipped. Let $P(\sigma| A_3)$ denote the probability of a given placement conditional on $A_3$'s knowledge. For every window $w$ we define the swap ratio $R_w$ as the maximum ratio between $P(\sigma | A_3)$ and $P(\sigma^w | A_3)$ across all $2^n$ consistent placements, and represent it in terms of the mass tilt $\beta_w$ of the window, with the ratio being infinite at $\beta_w=1/2$:
$$R_w = \max_{\sigma\in \{0,1\}^n}\frac{P(\sigma | A_3)}{P(\sigma^w | A_3)}=\frac{\frac{1}{2}+\beta_w}{\frac{1}{2}-\beta_w}, 0\leq\beta_w < 1/2$$ 
By its definition, the tilt does not depend on any particular value of the placement vector $\sigma$, and thus does not depend on anything $A_3$ does not know. In our case, due to assumption \#3 of the model, the ratio $P(\sigma | A_3)/P(\sigma^w | A_3)$ takes the same value for every $\sigma$, because the factors of all other windows cancel out, so the maximum is attained in every window and equals $R_w$. Given that $A_3$ knows the geometry of the instrument and exact mass fields that impact the motion of molecules at every location, they can compute the exact tilt of every window knowing the two locations and two masses. Let $\pi(l,m)$ be the probability that a molecule of mass $m$ lands in well $l$. 
Let window $w$ contain molecules $a$ and $b$ with masses $m_a > m_b$, $E$ and $L$ be the locations of the molecules, such that the location $E$ is reported earlier and $L$ later. By the model, the swap ratio is
$$r_w=\frac{\pi(E,m_a)\cdot\pi(L,m_b)}{\pi(E, m_b)\cdot\pi(L, m_a)}=\frac{g_E(m_a)\cdot g_L(m_b)}{g_E(m_b)\cdot g_L(m_a)}$$

and $R_w=\max(r_w, 1/r_w)$. For $r_w>1$, the direction of the tilt is such that the heavier molecule is likely to come first ($R_w=r_w=(\frac{1}{2}+\beta_w)/(\frac{1}{2}-\beta_w)$); for $r_w<1$, the direction of the tilt favors the lighter molecule ($r_w=(\frac{1}{2}-\beta_w)/(\frac{1}{2}+\beta_w)=1/R_w$). A window's tilt direction can also be read as the sign of $\log r_w$; $\beta_w$ is the tilt's magnitude.


\noindent\textbf{Lemma}. The most probable placement $\sigma_{max}$ bounded by 
$$P(\sigma_{max}|A_3)=\max_{\sigma\in \{0, 1\}^n}P(\sigma | A_3) \leq \prod_{w=1}^{n} (1/2+\beta_w)$$

and consequently, the conditional min-entropy is bounded by

$$H_{min}(\sigma | A_3) = -\log_2 P(\sigma_{max}|A_3)\geq n - \sum_{w=1}^{n} \log_2(1+2\beta_w) \geq n\cdot(1-\log_2(1+2\bar\beta))$$

with the loss factor bounded by $\log_2(1+2\bar\beta)$, where $\bar\beta=\frac{1}{n}\sum_{w=1}^{n}\beta_w$ is exactly the average tilt across windows (Methods). The secret placement $\sigma$ provides one tilt measurement in every window, from which we determine a statistical upper bound on the  mean tilt. We demonstrate the process on the example of NovaSeq X run SRR37356337.%

\noindent\textbf{Tilt measurement from the secret placement.} Under the model, the direction and magnitude of a window's tilt are a property of the window's two locations. We divide all windows into geometric classes within which the tilt is of consistent direction. Both the magnitude and the direction of the tilt must be measured with respect to the direction in which reads are emitted; in case of Illumina, this is a raster scan of every tile. As shown in Figure~\ref{fig:spatial-temporal}a, the most tilted windows with respect to the emission order are those around the edges, particularly those that wrap around a tile's row (last read in one row, and the first read in the next row), as well as those towards the start and end of the row. Table~\ref{tab:classes} shows the considered classes, where the frequency $\bar h_c$ of heavier-first outcomes over the $N_c$ windows of the class measures the tilt using the secret placement $\sigma$: the sign of $\bar h_c-\tfrac12$ measures the direction of the tilt and $|\bar h_c-\tfrac12|$ measures the magnitude, regardless of the magnitude variation within the class. We do not assume that the direction is common to the whole class, only to each of the $G=8$ strata of the lane (two surfaces per lane, each with four swaths) where it is verified for all strata (Methods; Supplementary Table S3); each stratum can have its own sign determined by the data. With $N_s$ windows and frequency $\bar h_s$ in stratum $s$, every sign pattern $\gamma\in\{-1,+1\}^G$ yields a candidate estimate
$\sum_s (N_s/N_c)\cdot\gamma_s\cdot(\bar h_s-\tfrac12)$. The successive outcomes form a bounded martingale difference sequence regardless of any dependence between them, so the Hoeffding--Azuma inequality~\cite{hoeffding1963probability, azuma1967weighted} bounds the deviation of all $2^G$
candidates at once, each at level $\varepsilon_{\mathrm{stat}}/(2^G \cdot C )$, giving one upper confidence limit per class,
$$\bar\beta_c^{+}=\sum_s \frac{N_s}{N_c}\Bigl|\bar h_s-\tfrac12\Bigr|+\sqrt{\frac{G\ln 2+\ln(C/\varepsilon_{\mathrm{stat}})}{2N_c}},$$
which fails with probability of at most $\varepsilon_{\mathrm{stat}}/C$ per class and $\varepsilon_{\mathrm{stat}}$ for all $C$ classes
together, with no independence assumption between windows, strata or classes. With $G=1$ the sum is the class frequency
$|\bar h_c-\tfrac12|$ and the standard confidence term $\sqrt{\ln(2C/\varepsilon_{\mathrm{stat}})/(2N_c)}$; the stratification cost is
$0.0009$ in $\lambda$ on lane~1 (Table~\ref{tab:classes}). A reversal of direction finer than a stratum would show in the per-tile census, which finds none beyond chance (Methods). 

In very rare cases, a window could hold a duplicate that survives the deduplication filter; such windows are forfeited: the census of Methods finds $n_f$ such windows using the secret placement, while the bound counts their outcomes as known to $A_3$. Due to concavity of the logarithm function, the loss over the remaining windows is $\lambda=\sum_{c=1}^{C} f_c\log_2(1+2\bar\beta_c^{+})$, and
$$H_{\min}(\sigma\mid A_3)\;\ge\;(n-n_f)\,(1-\lambda)=k_{\mathrm{run}}\qquad\text{with probability of at least }1-\varepsilon_{\mathrm{stat}},$$
conditional on the physical model of Section~\ref{sec:physics}; the most conservative reading charges every window at the worst class, $\lambda^{*}=\log_2(1+2\max_c\bar\beta_c^{+})$. The bound is on the min-entropy itself, not on a smoothed version, so no smoothing term enters.  On lane~1,
$\lambda=0.0069$ and $\lambda^{*}=0.037$ at $\varepsilon_{\mathrm{stat}}=2^{-32}$ (Table~\ref{tab:classes}): the mass channel gives the oracle adversary less than one bit in a hundred of the $n-n_f$ comparison bits, and even the single worst class less than four. Other lanes of the same run show similar results (Supplementary Note 3).

\noindent\textbf{Prediction from mass only.} The first order approximation of our physical model agrees with the measured tilt direction within every class: assuming a common overall mass distribution with location-dependent means, such that $g_E(m)$ and $g_L(m)$ are normal distributions with means $\mu_E$ and $\mu_L$ and the same deviation $\sigma$, then the direction of the window's tilt becomes the sign of $\log r_w=(m_a-m_b)(\mu_E-\mu_L)/\sigma^2$ and is defined by the mass distribution means at locations $E$ and $L$. In Table~\ref{tab:classes}, $\Delta_c=\mu_E-\mu_L$, the measured mean mass difference between the earlier and later emitted read within class $c$, predicts the direction and magnitude ($\Delta_c/(2\sqrt{\pi}\,\sigma)$) of class $c$. On lane~1 the two agree in every class: the wrap is lighter-first ($\Delta_c=-3.6$~bp, predicted $-0.0096$, measured $-0.0088\pm0.0006$), the last pair of a
row heavier-first ($+2.1$~bp, $+0.0055$, $+0.0052\pm0.0006$), the next two pairs weakly heavier-first, and the first pair and the
interior have no direction ($\Delta_c=0.01\pm0.04$~bp, $-0.00002\pm0.00012$ for the interior). The direction of the tilt holds on all eight lanes of the run and in each of its 64 lane/surface/swath strata, at every mass level within a class, and across tiles; in cases where some tiles appear reversed, the number of such tiles matches the expectation by chance (Methods; Supplementary Table S2).

\noindent\textbf{Other platforms.} The same analysis applies to PacBio in a simpler form (detailed analysis in Supplementary Note 1): the library preparation does not involve amplification and there are no sequencer-induced duplicates; the reads are therefore singletons by construction and no filter applies. The emission order is simpler and follows the well numbers of the $4{,}096\times6{,}144$ ZMW array row by row, and the tilt found by measurement along the emission order is far smaller than on Illumina: a Revio row holds about 2,045 reads against 26.2 on a NovaSeq~X raster row, so the emission order wraps in $0.05\,\%$ of the windows against $3.8\,\%$ on Illumina; the wrap class, whose two wells sit at opposite edges of the chip (red dots in Figure~\ref{fig:spatial-temporal}b), is the only class with a statistically visible direction: its direction is the opposite of that found in Illumina, and the mass model predicts it correctly. The wrap class tilt is 7$\times$ larger on PacBio compared to Illumina, but also 80$\times$ less frequent. The interior windows ($99.75\,\%$) have no resolvable tilt. The bounded loss is nevertheless similar, $\lambda=0.0071$ against $0.0069$ on lane~1, because of the sample size: Illumina lane 1 has 5$\times$ more reads than a PacBio cell and the statistical bound is tighter. The analysis is not directly replicable on nanopore systems, where we do not have a spatial map of all molecules at any time, and we leave it for future work.

\begin{table}[htbp]
\centering
\small
\setlength{\tabcolsep}{3.5pt}
\begin{tabular}{@{}l r r r r l r r@{}}
\toprule
 & & & \multicolumn{2}{c}{Tilt ($\times10^{-3}$)} & & \multicolumn{2}{c}{Bound ($\times10^{-3}$)} \\
\cmidrule(lr){4-5}\cmidrule(lr){7-8}
\textbf{Class} & Windows $N_c$ ($f_c$) & $\Delta_c$ (bp) & predicted & measured (se) & \textbf{Emitted first} & $\bar\beta_c^{+}$ & loss \\
\midrule
Row wrap & 791,710 (3.8\,\%) & $-3.61\pm0.17$ & $-9.6$ & $-8.8$ (0.6) & lighter & 13.1 & 1.42 \\
end-$0$ & 790,717 (3.8\,\%) & $+2.07\pm0.17$ & $+5.5$ & $+5.2$ (0.6) & heavier & 9.5 & 1.04 \\
end-$1$ & 791,293 (3.8\,\%) & $+0.53\pm0.17$ & $+1.4$ & $+0.7$ (0.6) & none & 5.7 & 0.62 \\
end-$2$ & 790,070 (3.8\,\%) & $+0.62\pm0.17$ & $+1.6$ & $+1.4$ (0.6) & none & 6.3 & 0.68 \\
First pair & 789,892 (3.8\,\%) & $+0.20\pm0.17$ & $+0.5$ & $+0.7$ (0.6) & none & 5.5 & 0.60 \\
Row interior & 16,789,896 (80.7\,\%) & $+0.01\pm0.04$ & $+0.03$ & $-0.02$ (0.12) & none & 1.1 & 2.55 \\
Cross-tile & 399 (0.002\,\%) & -- & -- & -- & & 500 & 0.02 \\
\midrule
\multicolumn{7}{@{}l}{$\lambda=\sum_c f_c\log_2(1+2\bar\beta_c^{+})$ at $\varepsilon_{\mathrm{stat}}=2^{-32}$, eight strata per class ($\lambda^{*}=\log_2(1+2\max_c\bar\beta_c^{+})=37$)} & \textbf{6.92} \\
\bottomrule
\end{tabular}
\caption{\textbf{The geometric classes of windows on lane~1 (NovaSeq~X run SRR37356337, filtered stream).}
A raster row is a run of consecutive retained reads with the tile and $y$ coordinate fixed, the class of a window is determined by the
raster positions of its reads: the wrap class consists of the last read of a row and the first read of the next; end-$k$ class consists of windows towards the end of the row that are separated by $k$ reads from the end of the row ($k=0$ is the last pair of the row); every
other window is row interior. $N_c$ counts the windows whose two masses are known and differ (0.3\,\% of windows are mass ties,
which carry no tilt); $f_c$ is the class's share of all 20,802,768 windows. $\Delta_c$ is the mean mass of the earlier read minus
that of the later read, from the masses alone; the mass-predicted tilt is $\Delta_c/(2\sqrt{\pi}\sigma)$ with $\sigma=106$~bp
(Methods), the measured tilt is $\bar h_c-\tfrac12$ with $\bar h_c$ the frequency of heavier-first outcomes, and its sign is the
measured direction (``none'' if below $2.5$ standard errors). $\bar\beta_c^{+}$ is the sign-free estimate over the lane's eight
surface--swath strata, which equals $|\bar h_c-\tfrac12|$ when all strata share the direction and exceeds it by at most $0.0007$
in the undirected classes, plus the Hoeffding--Azuma term for all $2^8$ sign patterns at $\varepsilon_{\mathrm{stat}}=2^{-32}$ with
$C=6$ classes (Methods); the loss is the contribution of individual class $f_c\log_2(1+2\bar\beta_c^{+})$ to $\lambda$. Windows whose two reads lie on different tiles are charged one full bit ($\bar\beta_c^{+}=\tfrac12$). The same directions are found on all eight lanes of the run and all 64 strata (Table S3 in Supplementary Note 3).}
\label{tab:classes}
\end{table}

\subsection{Information-Theoretic Extraction} 
\label{sec:it}
The bound of Section~\ref{sec:mass} says how much unpredictability the source holds under the model; given the generated random stream of $n$ bits of which at least $k_{\mathrm{run}}$ are unpredictable, a seeded leftover-hash (Toeplitz) extractor can produce a uniform key~\cite{ma2013postprocessing} that retains that unpredictability with a configurable probability of failure $\varepsilon_{\mathrm{ext}}$. The Toeplitz matrix maps the $n$ bits to
$$m=k_{\mathrm{run}}-2\log_2(1/\varepsilon_{\mathrm{ext}})$$
output bits whose joint distribution with the seed and with everything $A_3$ knows is within statistical distance
$\varepsilon_{\mathrm{ext}}$ of uniform as guaranteed by the leftover-hash lemma~\cite{tomamichel2011leftover}. The user provides two parameters: the standard $\varepsilon_{\mathrm{ext}}=2^{-128}$ has a fixed cost of only 256 bits, and $\varepsilon_{\mathrm{stat}}$ costs through
$\lambda$, which grows slowly as $\sqrt{\ln(1/\varepsilon_{\mathrm{stat}})}$. A key assembled from $L$ lanes fails with
probability at most $L\,(\varepsilon_{\mathrm{stat}}+\varepsilon_{\mathrm{ext}})$. 
On lane~1 of NovaSeq X run SRR37356337, $n=20{,}802{,}768$, $n_f=10{,}143$ including the ten windows reserved for census misses, and at
$\varepsilon_{\mathrm{stat}}=2^{-32}$, $\lambda=0.0069$, giving $k_{\mathrm{lane}}=20{,}648{,}706$ bits, i.e., $0.496$ bits per retained
read and $0.375$ per sequenced paired-end read of the lane, of which the extractor returns $m=k_{\mathrm{lane}}-256$. We extract only 16,777,216 bits (exactly 2MiB) using a provided seed (Methods), which is significantly below the measured bound, to generously account for model errors; at the extracted rate, the allowed loss is $\lambda=0.193$ with $\approx7.2\%$ tilt in every window, $\approx5.5\times$ the tilt of the worst class. We do not run output tests on the resulting bits, because it would not be informative: the seeded extractor by construction generates output that would pass such tests regardless of the amount of min-entropy. The extraction itself survives quantum side-information~\cite{tomamichel2011leftover}, the public seed can be fixed and reused across blocks.

\section*{Discussion}
\noindent\textbf{How unpredictable are our random bits?}
Assuming the public-content adversary ($A_1$), the bits we extract by the seeded extractor using the derived bound are provably unpredictable under our physical and threat models and come with information-theoretic security guarantees. The bound is valid for the run it was measured on; it must be remeasured for other runs. For experiments with designed molecules of uniform length, the singleton/multi-set constructions are also unpredictable under our physical model because the only physical property that creates bias, mass, is factored out, so the mass channel does not exist; in these applications, adversary $A_0$ is also more appropriate because the content's privacy matters. The high-yield singleton construction for routine WGS leaves a mass channel under $A_1$. One way to narrow that channel is to stratify the reads into classes of similar mass and extract randomness within a class only. Another solution is to ignore the mass channel given its overall impact on min-entropy is small in the examined half-bit construction, and use SHA-256 cryptographic hashing to hide any bias in final output of desired length, as done in DRAM-based generators~\cite{olgun2021quac}; such bits would carry only the computational security guarantees, yet they would be backed by real, although not fully quantified, physical unpredictability. Finally, statistically bounding min-entropy under higher yield constructions, such as windowed constructions beyond $W=2$, would allow higher yields of random numbers with information-theoretic security guarantees; it requires a more complex analysis and remains future work.

\noindent\textbf{Applications.} The high-quality random numbers produced by our methods have a wide range of uses, but the most direct uses we see are within the system that generated them: securing genomic or DNA storage data, without the need to rely on and trust external sources of randomness. Given the long lifetime of DNA storage, measured in millennia under robust chemical preservation~\cite{grass2015}, the rapid improvements in quantum computing, and potential resolution of important conjectures in mathematics that guard computational cryptography, DNA storage requires encryption techniques that are robust to adversaries with infinite computational resources, and that requires high-quality random numbers in sufficient quantity.

\noindent\textbf{Why does yield matter?}
On Illumina platforms, the high yield of random bits relative to the sequenced content has important implications on the privacy of that content, as it could allow for employment of strong encryption techniques such as one-time pad (OTP)~\cite{vernam1926}. To encrypt a message of length $m$, OTP requires at least $m$ high-quality random numbers that were never used before, creating a cipher-text that is unbreakable to the extent the employed random bits are unpredictable~\cite{shannon:otp}. The regular operation of DNA storage would therefore produce more random bits than the system needs, which makes DNA storage the first storage system that can be self-sufficient in terms of high-quality random bits needed for its security; given its high density, DNA storage could serve as a medium to store large random keys. Similarly, for WGS, the random bits produced while sequencing a genome could be used to encrypt that or another genome or its confidential parts. If the genome itself is private, then the assumed adversary is $A_0$, otherwise $A_1$.

\noindent\textbf{Secure Sequencing.}
The most fragile part of our method is not predictability of the produced bits but the security of the end-point: DNA sequencers were not originally designed for secure randomness extraction and they often run off-the-shelf operating systems and transfer raw sequencing outputs over untrusted networks and are prone to attacks~\cite{cisa2023illumina}; in such settings, it takes a much less sophisticated adversary to steal the random bits than to predict them. However, the increasingly widespread use of WGS in human medicine requires rethinking the privacy of the sequencing process. The need for secure sequencing in the context of randomness is aligned with the needs of both genome sequencing and DNA data storage operation. Under our model, the sequencing output can be public, but it must be stripped of the sequencing order, spatial coordinates, and temporal timestamps, as they are the secret key material and these metadata are not relevant for genomic analyses. Reads filtered out by deduplication can be known publicly along with their full metadata.

\noindent\textbf{Secure flow-cell disposal.} Due to DNA stability, discarded flow-cells retain DNA in sufficient quantity and quality to enable successful re-sequencing~\cite{ney2021dna}. In our case, the DNA sequences are public, but access to used flow-cells could reveal, with some precision, the location of molecules even months after sequencing~\cite{cho2021microscopic}. Our threat model requires secure disposal of flow-cells, which can be achieved by chemical treatment or short exposure to high temperature~\cite{ney2021dna}. The secure disposal protocols of flow-cells are identical whether the goal is to ensure privacy of the sequences or of their locations,  which is another example of alignment between the needs of private randomness extraction and private DNA sequencing.




\section*{Methods}

\noindent\textbf{Emission order and the unit of analysis.} 
Illumina flow-cells are divided into physically separate lanes that are independently loaded and represent the unit of randomness analysis. For the purpose of imaging, each lane is hierarchically organized: one or two horizontal surfaces further divided into several horizontal swaths, and all of them vertically divided into tiles; a tile is a rectangular imaging segment covering thousands to millions of reads. The emission order is the standard flow-cell readout order (ordered by lane, surface, swath, tile, and the raster scan within each tile). The NovaSeq~X run \texttt{SRR37356337} consists of eight lanes with concatenated outputs; we split the file by lane and analyze each lane independently. The unit of analysis for PacBio is one independently loaded cell. PacBio datasets are often shared as post-processed and organized by genomic coordinates, so  the reads are resorted by the ZMW well number into its native row-major order. On nanopores, the basecaller batches reads and delivers them in non-chronological order, so we reorder the reads of each channel by \texttt{start\_time} and treat every channel as its own emission sequence.

\noindent\textbf{Molecule identity and the canonical order.} 
All generators establish the \emph{identity} of molecules for the purpose of deduplication and lexicographic ranking. For DNA storage molecules, it is their designed reference. For routine WGS the identity is a public function of the sequences and the reference genome: the identity of a pair is its genomic footprint, the reference sequence, strand and unclipped 5$'$ end of each mate (leading soft or hard clips subtracted on the forward strand, trailing clips added on the reverse strand), the pair key of Picard MarkDuplicates~\cite{Picard2019toolkit}; the canonical order ranks the retained read pairs by comparing the reference footprint of read~1 and then of read~2 (if unresolved). The footprint tolerates sequencing errors and clipping differences between duplicates. For PacBio and nanopore the identity is the read itself, singleton by construction, and the canonical order is the lexicographic order of the reads. For the random-synthesis libraries, the identity key is the first 64 bases of each read (the random region), grouped first by exact identity and then by edit distance, which makes it resistant to long chains of synthesis and sequencing errors.

\noindent\textbf{The singleton generator.} Given the $N$ singleton reads with unique identities (designed or genomic) in emission order and their lexicographical ranks, we compute the Lehmer code $L_i=\lvert\{j>i:\mathrm{rank}_j<\mathrm{rank}_i\}\rvert$~\cite{lehmer1960teaching}  in $O(N\cdot\log N)$ time using a Fenwick tree~\cite{fenwick1994new}. Individual choices at every step are represented as digits in their own radix (at position $i$ radix $N-i$) and accumulated into a mixed-radix integer in chunks of at most $2^{4096}$. From each chunk the largest number of bits its range supports is emitted by power-of-two rejection: if the supported range of the chunk is [0, $R$), and the outcome is below $2^k$, where $k=\lfloor\log_2R\rfloor$, then $k$ bits of outcome are emitted; otherwise, $2^k$ is subtracted from both the outcome and the range, and the procedure is repeated recursively on the remainder. The procedure loses at most two bits per chunk, realizing 99.97\% of the possible yield ($\log_2 N!$) on every stream reported.

\noindent\textbf{The multi-set generator.} We process the classes in their canonical order: for each class $j$, the positions of its $k_j$ duplicates are encoded as ranks among the positions still available after the placement of previous classes. Ranking of placement options for each individual class $j$ uses \emph{colexicographic} order: $R_j=\sum_{i=1}^{k_j}\binom{r_i}{i}$ with $r_1<\cdots<r_{k_j}$, which is bounded by $\binom{T_j}{k_j}$ for $T_j$ free positions; the pair $(R_j,\binom{T_j}{k_j})$ is pushed into the same chunked packer used for the singleton generator, which telescopes to $\approx\log_2\!\bigl(N!/(\prod_j k_j!)\bigr)$ bits.  

\noindent\textbf{Admissible filters and duplicate survivors.} For the purpose of the min-entropy analysis, any filtering of reads, including deduplication, must be replicable by the public adversary for the bound to hold. Removal of duplicates based on their proximity within the sequencer, as done in Section~\ref{sec:storage}, is not permissible in the context of the analysis as it requires the knowledge of the secret and would change what the bound was conditioned on. If there are remaining duplicates that survived the public filter but can be identified using the secret knowledge of the coordinates, their windows should be assumed as forfeited to the adversary rather than removed from the stream.

\noindent\textbf{Exact filters by library type.} \emph{Routine WGS (Illumina).} Reads are mapped to the GRCh38 analysis set with minimap2 (\texttt{-ax sr})~\cite{li2018minimap2}. A pair is retained if neither read contains an N, both mates map as a proper pair with mapping quality $\ge20$, and its footprint, defined by the starting and ending position on its chromosome, is unique within the lane (any footprint set of size two or more is entirely removed). We further remove a pair if either of its ends is shared with another retained pair of the lane. The last rule removes the duplicates whose second mate was aligned elsewhere by a sequencing error, which share one end with their original but not both. 
\emph{DNA Storage libraries.} Reads are mapped to the designed strands with minimap2 (\texttt{-ax sr}); a read is retained if its primary alignment has mapping quality $\ge20$, its mate maps to the same strand, and neither read contains an N. Reads with another read of their strand on the same tile within the instrument's duplication radius are removed with their originals: 2,500 coordinate units on the NovaSeq~6000, 40 units plus the overlap of consecutive tiles on the NextSeq~500, 100 units on the MiSeq; the radius threshold comes from the pair-distance census below rather than from vendor defaults. 
\emph{Random-synthesis libraries.} No read is discarded for quality; a read enters the stream only if no other read of its run lies within edit distance~7 of its 64 random bases. 
\emph{PacBio.} No filter beyond the re-sort into ZMW order; HiFi reads are singletons by construction. \emph{Nanopore.} No filter used, the reads are sorted per-channel in start-time order; the PromethION run used here is a simplex run, so no read is a designed copy of another. On a duplex run the second strand of each duplex pair would have to be treated as a copy. \emph{Failure demonstration stream.} The raw \texttt{ERR17229740} streams of Supplementary Note~5 are unfiltered by design.

\noindent\textbf{Duplicate Radius on Illumina.} For analyses that look at spatial coordinates (DNA storage, random synthesis), for each run we determine the distance between copies of one molecule on the same tile and compare it with a simulated Monte Carlo placement within a tile. The excess duplicates decay smoothly to $\approx2{,}500$ units on the patterned iSeq~100 and NovaSeq~6000 cells; duplicates are largely absent on the MiSeq; the numbers in Section~\ref{sec:singleton} count duplicates as optical/ExAmp if they are on the same tile and within the distance of 2,500 units.

\noindent\textbf{Residual WGS Duplicates on Illumina.} The public-content filter conservatively removes duplicates lane-wide, regardless of their proximity. With very low probability, duplicates can escape the filter; to estimate their number, we exhaustively count them using the secret knowledge of coordinates. Considered pairs are 1) every pair of retained reads whose R1 or R2 unclipped 5$'$ ends lie within 5~bp on the same chromosome and both aligned in the same orientation; these cover potential duplicates that map to slightly different coordinates due to sequencing errors around the ends, regardless of their spatial distance; and 2) every pair of retained reads that lie within 100 coordinate units on the same tile; these cover all spatially close molecules regardless of their content. Each candidate pair is then compared base by base at offset zero on both mates, counting mismatched positions (Hamming distance). We mark a pair as real duplicates if they start at the same fragment end and differ by at most 40 positions on either mate. Independently created fragments that happen to start a few bases apart produce shifted reads, which is common at standard coverage, and edit distance would wrongly identify them as duplicates. Edit distance is used only for spatially close pairs whose first 16 bases agree on at least one mate, to catch a copy carrying an indel error later in the read. $n_f$ counts the affected windows, holding at least one identified duplicate. On lane~1 the census examines 27.4 million candidate pairs and finds 5,435 duplicate pairs in 4,765 connected components, with $n_f=10{,}133$ affected windows; 90 of the pairs are spatially close (within 100 units) duplicates whose both mates were aligned elsewhere by sequencing errors, and they represent the filter's likely genuine survivors; the rest are independent molecules conservatively forfeited. 

The census procedure is validated against the 3.25 million footprint pairs that the filter identified: among the 3.08 million pairs within 100 units of each other (spatially close duplicates), the fraction missed by census is $1.4\times10^{-5}$ ($3.5\times10^{-5}$ before the edit-distance rescue); among the 2.86 million pairs where both mates are identical regardless of spatial distance (duplicates by content), 98.5\,\% lie within 100 units and 1.2\,\% on other tiles or beyond 2,500 units, which we attribute to independently created identical molecules. Assuming a Poisson process, the expected number of surviving pairs the census itself missed is $5{,}435\times1.4\times10^{-5}=0.07$, and is covered at the level $2^{-32}$ of the bound by forfeiting ten more windows. We charge survivors by forfeiture: every window holding a potential surviving duplicate is deducted from the count, and the mass bound is applied conditionally on their presence. The forfeited windows change no class frequency by more than $5\times10^{-4}$.


\noindent\textbf{Independent source measurements.}
To measure min-entropy independently of any model or adversary, we follow the NIST SP~800-90B standard~\cite{turan2018recommendation} in its native binary mode (Suppl. Note 2). The ten non-IID estimators are applied to contiguous 1-Mbit chunks from the start of a half-bit stream, the per-chunk values are averaged, and the minimum of the ten averages is the estimate. Every measurement is read against a reproducible uniform null assessed identically: 100 sequences of 1~Mbit produced by AES-256 in counter mode from the seeds \texttt{DNA\_RANDOMNESS\_AES-256-CTR\_1M\_seed\_00} to \texttt{\_99} (key $=$ SHA-256 of the seed string, zero IV, the first 125,000 keystream bytes, bits most-significant first). For streams shorter than 100Mbit: the deviation of an $n$-chunk stream is $z=(\bar x-\mu_0)/(\sigma_0/\sqrt n)$ where $\mu_0$ and $\sigma_0$ are the null's mean and standard deviation over its own 100 chunks. For independent uniform bits the MCV estimator has an analytic expectation at $10^6$ bits of 0.9951 ($-\log_2$ of the 99\,\% upper confidence limit on $\max(\hat p,1-\hat p)$); the null's mean of 0.9953 has a standard error of 0.00007, thus the table's null column is read with that error, not as an exact constant.

\noindent\textbf{The mass bound and its estimation.} For the two-read thought experiment of Section~\ref{sec:singleton_wgs}, adversary $HA_1$ who knows that the longer molecule comes first with probability $\tfrac12+\beta$ but not the sequences predicts the comparison bit correctly with probability $\tfrac12+\beta|\tau|$, thus the per-bit loss $\log_2(1+2\beta|\tau|)$, whose first-order expansion is $2\beta|\tau|/\ln2\approx2.9\beta|\tau|$. The lemma of Section~\ref{sec:mass} is the Santha--Vazirani min-entropy bound for a sequence of bits whose conditional bias never exceeds $\beta_w$~\cite{santha1986generating}: $P(\sigma\mid A_3)\le\prod_w(\tfrac12+\beta_w)$ by the chain rule, and $\sum_w\log_2(1+2\beta_w)\le n\log_2(1+2\bar\beta)$ by the arithmetic/geometric mean inequality. The class means are estimated on the windows of the filtered lane whose two masses are known and differ; 0.3\% of windows result in a length tie, which gives $r_w=1$ under the model and these are not counted. The Hoeffding--Azuma inequality~\cite{hoeffding1963probability,azuma1967weighted} bounds every class frequency, and the stratified sign-free estimate with $G$ strata of Section~\ref{sec:mass} takes the limit of each of the $2^G$ sign patterns of a class at level $\varepsilon_{\mathrm{stat}}/(2^G\cdot C)$, such that the union over all sign patterns and classes fails with probability at most $\varepsilon_{\mathrm{stat}}=2^{-32}$; The stratum $s$ is determined by the lane's eight surface/swath units, the finest partition at which the direction of every row class is verified unit by unit: finer partitions introduce noise and cost more than they resolve; splitting strata into four segments along the lane raises $\lambda$ from 0.0069 to 0.0091 on lane~1; splitting into tiles (781 units of $\approx1{,}000$ windows, with a standard error of 0.016 against tilts of 0.01) raises $\lambda$ to 0.033. Below the swath, we validate that a common tilt direction is held across tiles: a tile whose own tilt has the opposite sign at $z<-2$ occurs 26 times among the 6,176 wrap tiles of the run and 47 times among the last-pair tiles, against 24.5 and 47.9 expected if every tile shared its stratum's direction, and at $z<-3$ none and 2 times against 0.9 and 2.1 expected; within tiles the eight $y$ bands share the class direction.

\noindent\textbf{Definition of geometric classes on Illumina.} A raster row contains the consecutive retained reads with the fixed tile and $y$ coordinate in the instrument readout order; windows are the consecutive pairs of reads. A window belongs to a \emph{row wrap} class if its later read opens a new row within the same tile; three \emph{end-$k$} window classes ($k=0,1,2$) define windows towards the end of the row: $k$ reads separate the window from the end of the row ($k=0$ is the last window of a row that does not wrap); in a \emph{first pair} window, the earlier read opens its row and it is not an end-$k$ window; other windows form the \emph{interior} class; a window whose reads belong to different tiles (399 on lane~1) is charged a full bit. The tilt magnitude predicted from mass only $\Delta_c/(2\sqrt{\pi}\sigma)$ follows from the swap ratio with $g_E$ and $g_L$ being normal with means $\mu_E,\mu_L$ and a common spread $\sigma$ ($106$~bp on lane~1, mass is approximated by length), which gives $\beta_w=\tfrac12\tanh\bigl(\Delta_c(m_a-m_b)/2\sigma^2\bigr)$ per window, and from $\mathbb{E}|m_a-m_b|=2\sigma/\sqrt\pi$ for two masses drawn from one normal distribution.

\noindent\textbf{Extraction.} The public seed of the Toeplitz matrix is derived as the uniform null is: by AES-256 encryption in the counter mode using \texttt{DNA\_RANDOMNESS\_TOEPLITZ\_SEED\_AES-256} as a seed string (key = SHA-256 of the seed string, zero IV) the first $n+m-1=$37,579,983 bits taken, most-significant bits
first, such that $T_{j,i}=s_{m-1+i-j}$. With $n=$20,802,768 bits of input from lane 1 it outputs $m=$16,777,216 bits. The $n$ input bits and $m$ output bits are shared with the code.

\noindent\textbf{Assumptions of the guarantee.} The bound is information-theoretic conditional on the physical model and on the inability of the adversary to observe or influence the placement microstate at its own resolution while it forms. The adversary can have unlimited computing and memory resources. The extraction must be done within a trusted endpoint and the key must be transported securely. Everything that encodes the molecule-to-position pairing (file order, flow-cell coordinates, timestamps) is secret material, so a released run must be published with deterministically sorted sequences and the secret-revealing metadata removed. Used flow cells must be disposed of as described in the Discussion. 

\noindent\textbf{Datasets.} All sequencing datasets are publicly available, and their accessions or download paths are in the data availability statement. The bound is measured on all lanes of the NovaSeq~X HG002 run \texttt{SRR37356337} (BioProject \texttt{PRJNA1427896}). The NovaSeq~6000 WGS dataset is lane~2 of the HG002 release at $58\times$ coverage and its $34\times$ subsample, both released by Google; the PacBio datasets are from the GIAB 2024Q4 HG002 Revio release, rep2 cell \texttt{m84039\_241002\_040926\_s1} and the rep1 cell of the same release, with all four cells of the run used for the tilt direction check; the nanopore dataset is from the ONT open-data HG002 run \texttt{gm24385\_q20\_2021.07} (2,456 pores; Table~\ref{tab:summary}). The random-synthesis libraries are the three iSeq~100 runs of Meiser et al.\ (figshare 12941786); the storage libraries are from Organick et al.\ (NextSeq~500), the DNA Fountain master pool from \texttt{ERR1816980} (MiSeq), and our high-coverage library (NovaSeq~6000) is ENA \texttt{PRJEB120981}; the output test failure demonstration run is lane~8 of the NovaSeq~X Hi-C run \texttt{ERR17229740}.

\noindent\textbf{Software and reproducibility.} 
All code is implemented in Python~3 with numpy and gmpy2; alignments by minimap2~2.28~\cite{li2018minimap2} and samtools~1.21, footprint sets identified with Picard MarkDuplicates (\texttt{TAG\_DUPLICATE\_SET\_MEMBERS}) are cross-checked against our own footprint grouping, BAM access with pysam~0.24, exact Levenshtein distances with rapidfuzz~3.14, output tests with NIST STS~2.1.2~\cite{bassham2010sp} and DieHarder~3.31.1~\cite{brown2013dieharder}, source measurements with SP~800-90B EntropyAssessment (commit \texttt{8924f15})~\cite{turan2018recommendation}. All results are reproducible from the shared code and public datasets. The null sequences are reproducible from the seed strings provided.

\noindent\textbf{Use of AI tools.}
Claude (Anthropic) AI was used to proofread the manuscript for language and factual errors, assist with data-related code development, and format the tables. All AI-assisted output was fully reviewed by the authors, who take full responsibility for its accuracy.

\section*{Code availability}
The source code for all generator constructions, along with the scripts needed to reproduce the main results, is shared with this manuscript, including the input and output of the extractor in Section~\ref{sec:it}. The code will be released publicly with a DOI upon publication.

\section*{Data availability}
All inputs are public sequencing datasets, and all results are reproducible from the public FASTQ/BAM files: the Meiser et al.\ random-synthesis libraries (figshare~12941786), the low-coverage DNA-storage library of Organick et al.\ (NextSeq~500; reads and reference strands at \url{https://github.com/uwmisl/data-nbt17}), DNA Fountain master pool from \texttt{ERR1816980} (ENA study PRJEB19305), our high-coverage DNA-storage library (ENA study \texttt{PRJEB120981}: raw reads \texttt{ERR17574201}, designed references \texttt{ERZ29737117}). The Illumina NovaSeq~X dataset is from the GIAB HG002/NA24385 run (the Weill Cornell 25B~v1.3 trio, BioProject \texttt{PRJNA1427896}: \texttt{SRR37356337}). The Illumina NovaSeq~6000 run is from the Google \texttt{brain-genomics-public} DeepVariant benchmarking release, 35$\times$ (34 measured) and 60$\times$ (58 measured) coverage samples (35$\times$ at \url{https://storage.googleapis.com/brain-genomics-public/research/sequencing/fastq/novaseqx/HG002.novaseq6000.35x.R1.fastq.gz} and the matching \texttt{R2}, 60$\times$ at \url{https://storage.googleapis.com/brain-genomics-public/research/sequencing/fastq/novaseqx/HG002.novaseq6000.60x.R1.fastq.gz} and the matching \texttt{R2}). The four PacBio Revio HiFi cells are available from the GIAB 2024Q4 Revio release \url{https://downloads.pacbcloud.com/public/revio/2024Q4/WGS/GIAB_trio/}, and Oxford Nanopore PromethION is the ONT open-data release \url{s3://ont-open-data/gm24385_q20_2021.07/basecalls/20210702_1659_2A_PAG25415_51bbc449/}, indexed at \url{https://registry.opendata.aws/ont-open-data/}. The demonstration run is \texttt{ERR17229740} (a Wellcome Sanger Institute / Darwin Tree of Life \emph{Artemisia norvegica} Hi-C run, study PRJEB112965).

\bibliographystyle{alpha}
\bibliography{sample}

\section*{Acknowledgments}
We thank Dr Cheng Kai Lim who provided help with preparation of our DNA storage libraries for NGS sequencing, the results of which are included in this paper, and Dr Deepak Sharma for helping us experiment with our own nanopore sequencing runs and learn the hands-on aspects of the technology. We thank Dr Karin Strauss from Microsoft Research and University of Washington, for her feedback in early stages of our research, and Dr Divesh Aggarwal from National University of Singapore for his advice on min-entropy extractors. 

\section*{Funding}
This research was supported by the National University of Singapore's School of Computing under the grant A-8003871-00-00, by the Ministry of Science, Technological Development, and Innovation of the Republic of Serbia under contract number 451-03-33/2026-03/200223, by the European High-Performance Computing Joint Undertaking (EuroHPC JU) under grant agreement No-101263280, and by the Advanced Research and Technology Innovation Centre (ARTIC) at the National University of Singapore under grant FCT-RP1 A-0008129-00-00. The research was partially conducted at the premises of the Palace of Science, the Miodrag Kostić Endowment.

\section*{Author Contributions}
P.S. devised the multi-set construction targeted at DNA storage datasets. G.Y.G. devised the singleton construction for extraction of randomness from a unique permutation of DNA reads. D.J. initiated and supervised the project and devised the half-bit construction. All authors contributed to the design and analysis of the final constructions and experiments. B.G. performed independent min-entropy measurements for all platforms. M.D.J. and D.J. derived the physical model and the statistical min-entropy bound for WGS sequencing. All authors participated in the writing of the manuscript. 
 
\section*{Competing Interests}
The authors declare no competing interests.

\end{document}